\documentclass[final,5p,times,twocolumn]{elsarticle}
\usepackage{amsmath,amssymb,amsthm,bm}
\usepackage{graphicx,booktabs}
\usepackage[colorlinks=true,linkcolor=blue!60!black,citecolor=blue!60!black,urlcolor=blue!60!black]{hyperref}
\usepackage{xcolor}
\newcommand{\dd}{\mathrm{d}}
\newtheorem{proposition}{Proposition}
\journal{Physics Letters B}

\begin{document}
\begin{frontmatter}
\title{Exact horizon fluxes, NHEK throat and the Meissner effect of genuine Kerr--Bertotti--Robinson black holes}

\author[uoh]{Abeer M. Albalahi}
\ead{a.albalahi@uoh.edu.sa}

\author[umt]{M.~Rizwan}
\ead{mrizwan.math@gmail.com}

\author[uoh]{Amjad E. Hamza}
\ead{ae.hamza@uoh.edu.sa}

\author[pu]{Z.~Yousaf\corref{cor1}}
\ead{zeeshan.math@pu.edu.pk}

\author[uoh]{Akbar Ali}
\ead{ak.ali@uoh.edu.sa}

\cortext[cor1]{Corresponding author}

\affiliation[uoh]{organization={Department of Mathematics, College of Science, University of Ha'il},
            city={Ha'il},
            postcode={2440},
            country={Saudi Arabia}}

\affiliation[pu]{organization={Institute of Mathematics, University of the Punjab},
            addressline={Quaid-i-Azam Campus},
            city={Lahore},
            postcode={54590},
            country={Pakistan}}

\affiliation[umt]{organization={Department of Mathematics, University of Management and Technology},
            city={Johar Town Campus, Lahore},
            postcode={ 54782},
            country={Pakistan}}

\begin{abstract}
The genuine Kerr--Bertotti--Robinson spacetime (Kerr--BR$_0$) is an exact Einstein--Maxwell solution describing an uncharged rotating black hole in an asymptotically uniform Bertotti--Robinson magnetic field $B$. We compute its horizon electromagnetic data exactly in $B$. The magnetic and electric fluxes through every polar cap of a non-extremal horizon are obtained in closed form and are proportional to the Hawking temperature, $\Phi_N=8\pi\tilde B\,M\,T_H\,S$ with $\tilde B=\sqrt{K}\,b\,B$. They coincide exactly with the fluxes of Wald's test field on a Kerr black hole with the same mass and angular momentum. We prove that the near-horizon limit of every extremal Kerr--BR$_0$ black hole is the vacuum NHEK geometry with $M=ab$ and that the near-horizon Maxwell field vanishes. Hence the external field is completely expelled from the extremal horizon for every admissible $B$, and, unlike for the original (charged) Kerr--BR solution, expulsion is not tied to a static near-horizon limit. We also show that extremal configurations require $aB\le\tfrac12$, give the field strength in compact form, and derive the conformal-factor identities at the extremal horizon that replace those used for the original solution.
\end{abstract}

\begin{keyword}
Exact Einstein--Maxwell solutions \sep Kerr--Bertotti--Robinson black hole \sep Meissner effect \sep near-horizon geometry \sep magnetic flux
\end{keyword}
\end{frontmatter}

\section{Introduction}\label{sec:intro}
Black holes immersed in external magnetic fields are the basic setting for electromagnetic energy extraction and jet formation \cite{Blandford1977}. For a Kerr black hole in an asymptotically uniform test magnetic field, described by Wald's solution \cite{Wald1974}, the flux through the horizon vanishes when the hole becomes extremal \cite{King1975,BicakJanis1985}. This black-hole Meissner effect also holds in Melvin-type exact solutions \cite{Ernst1976,ErnstWild1976,BicakHejda2015}. More generally, it holds for extremal uncharged stationary axisymmetric horizons treated as weakly isolated horizons \cite{Gurlebeck2017}. For charged holes only the externally sourced flux is expelled \cite{Gurlebeck2018}, and in conducting magnetospheres the expulsion is largely suppressed \cite{Komissarov2007}.

Podolsk\'y and Ovcharenko found a type-D Kerr black hole in the uniform field of the Bertotti--Robinson (BR) universe \cite{Podolsky2025,Bertotti1959,Robinson1959}. Embedding it into a Kerr--Newman--BR (KN--BR) family showed that this solution carries a special charge. The same work identified the genuine uncharged solution Kerr--BR$_0$, whose weak-field limit is the Wald field \cite{Ovcharenko2026genuine}. The thermodynamics of Kerr--BR$_0$ was obtained in Ref.~\cite{Kubiznak2026} (see also \cite{Zhang2026}), and its Penrose processes in Ref.~\cite{Wu2026}. The global structure of the extended KN--BR spacetime was studied in Ref.~\cite{Zhou2026}. For the original, charged, extremal solution, Siahaan derived the near-horizon geometry \cite{Siahaan2026kerrcft} and proved a Meissner effect \cite{Siahaan2026meissner}, and there the flux vanishes only in the static limit $aB\to1^-$. Table~\ref{tab:lit} summarises this literature.

\begin{table*}[t]
\centering\small
\caption{Recent work on Kerr--BR black holes relevant here.}\label{tab:lit}
\begin{tabular}{@{}lll@{}}
\toprule
Ref. & Solution & Main result\\
\midrule
\cite{Podolsky2025} & original Kerr--BR & new type-D solution\\
\cite{Ovcharenko2026genuine} & KN--BR, Kerr--BR$_0$ & original is charged, genuine solution, Wald limit\\
\cite{Kubiznak2026,Zhang2026} & Kerr--BR$_0$, KN--BR & $T,S,J,M$, first law, Smarr\\
\cite{Siahaan2026kerrcft,Siahaan2026meissner} & original Kerr--BR & NH geometry, flux $\to0$ as $aB\to1^-$\\
\cite{Wu2026} & Kerr--BR$_0$ & Penrose processes\\
This work & Kerr--BR$_0$ & exact fluxes, NHEK, Meissner effect\\
\bottomrule
\end{tabular}
\end{table*}

The horizon fluxes of Kerr--BR$_0$ have not been computed. Expulsion at extremality is already predicted by the general theorem of Ref.~\cite{Gurlebeck2017}, so we do not claim that statement as new. Our contributions concern the explicit structure behind it. First, we obtain the exact non-extremal cap fluxes, both magnetic and electric, and show that they are proportional to $T_H$. Second, we show that they are identical to the Wald fluxes on a Kerr black hole with the same mass and angular momentum. Third, we prove that the near-horizon limit of the extremal solution is exactly NHEK with a vanishing Maxwell field. Fourth, we explain why the original solution behaves differently.

The paper is organised as follows. Section~\ref{sec:metric} presents the solution, its field strength and its limits. Section~\ref{sec:horizon} discusses horizons and extremality. Section~\ref{sec:thermo} collects the thermodynamic quantities. Section~\ref{sec:flux} derives the exact magnetic and electric horizon fluxes and the Wald correspondence. Section~\ref{sec:nh} obtains the near-horizon geometry and field of the extremal solution. Section~\ref{sec:meissner} proves the Meissner effect and compares it with the original solution. Section~\ref{sec:disc} discusses the results, and Section~\ref{sec:conc} concludes.

We use the signature $(-,+,+,+)$, units $G=c=1$, and the Einstein--Maxwell equations
\begin{equation}
G_{\mu\nu}=2\big(F_{\mu\alpha}F_\nu{}^{\alpha}-\tfrac14 g_{\mu\nu}F_{\alpha\beta}F^{\alpha\beta}\big),\quad \nabla_\mu F^{\mu\nu}=0 .\label{eq:EM}
\end{equation}

\section{The genuine Kerr--BR$_0$ solution}\label{sec:metric}
In the form of Ref.~\cite{Kubiznak2026}, with $\varphi\sim\varphi+2\pi$,
\begin{align}
\dd s^2={}&\frac{1}{\Omega^2}\Big[-\frac{Q}{\rho^2}\Big(\frac{\dd t}{\beta}-\frac{a\sin^2\!\theta}{K}\dd\varphi\Big)^{2}+\frac{\rho^2}{Q}\dd r^2+\frac{\rho^2}{P}\dd\theta^2\nonumber\\
&+\frac{P\sin^2\!\theta}{\rho^2}\Big(\frac{a\,\dd t}{\beta}-\frac{r^2+a^2}{K}\dd\varphi\Big)^{2}\Big],\label{eq:metric}
\end{align}
with constants $b^2=1+m^2B^2$, $K_a=1-a^2b^2B^2$, $K=b^2K_a=1+B^2(m^2-a^2b^4)$, and
\begin{align}
&\rho^2=r^2+a^2\cos^2\theta,\qquad \Delta=b^2(r^2+a^2)-2mr,\nonumber\\
&P=\sin^2\theta+K\cos^2\theta,\qquad Q=I\Delta,\qquad I=K_a+B^2\Delta,\nonumber\\
&\Omega^2=K_a+B^2\Delta\sin^2\theta=K_a\cos^2\theta+I\sin^2\theta .\label{eq:functions}
\end{align}
The second form of $I$ follows from $I=(1-mB^2r)^2+B^2r^2=1+B^2(\Delta-a^2b^2)$. Completing the square, $I=B^2b^2(r-m/b^2)^2+b^{-2}>0$, so the conformal factor is regular whenever $K_a>0$, and $\Omega^2=K_a$ on both axes. The factor $1/K$ removes the conical singularities on both half-axes. The constant $\beta$ normalises $\partial_t$, and thermodynamics fixes $\beta=b$ \cite{Kubiznak2026}. The Maxwell potential is \cite{Kubiznak2026,Ovcharenko2026genuine}
\begin{align}
A_t&=-\frac{aB}{\beta\Omega}\mathcal N_1,\qquad A_\varphi=\frac1K\Big[\frac{B}{\Omega}\mathcal N_2+\frac{\Omega-1}{\Omega B}\Big],\label{eq:potential}\\
\mathcal N_1&=b^2-\frac{mr(1+\cos^2\theta)}{\rho^2},\nonumber\\
\mathcal N_2&=a^2b^2-\frac{mr(a^2-r^2)\sin^2\theta}{\rho^2},\nonumber
\end{align}
where additive constants are pure gauge.

The independent components are $F_{tr}=-\partial_rA_t$, $F_{t\theta}=-\partial_\theta A_t$, $F_{r\varphi}=\partial_rA_\varphi$ and $F_{\theta\varphi}=\partial_\theta A_\varphi$. We use
\begin{equation}
\partial_r\Omega=\frac{B^2\Delta'\sin^2\theta}{2\Omega},\qquad \partial_\theta\Omega=\frac{B^2\Delta\sin\theta\cos\theta}{\Omega},\label{eq:dOm}
\end{equation}
where $\Delta'=2b^2r-2m$, together with the identity $B^{-1}-B\mathcal N_2=\mathcal X/B$, where
\begin{equation}
\mathcal X\equiv K_a+\frac{B^2mr(a^2-r^2)\sin^2\theta}{\rho^2}.
\end{equation}
This identity follows from $1-a^2b^2B^2=K_a$. With $\partial[(\Omega-1)/(\Omega B)]=\partial\Omega/(\Omega^2B)$ one finds
\begin{align}
F_{tr}={}&\frac{aB}{\beta}\Big[\frac{m(1+\cos^2\theta)(r^2-a^2\cos^2\theta)}{\Omega\rho^4}-\frac{\partial_r\Omega}{\Omega^2}\mathcal N_1\Big],\label{eq:Ftr}\\
F_{t\theta}={}&\frac{aB}{\beta}\Big[\frac{2mr(r^2-a^2)\sin\theta\cos\theta}{\Omega\rho^4}-\frac{\partial_\theta\Omega}{\Omega^2}\mathcal N_1\Big],\\
F_{r\varphi}={}&\frac{B\sin^2\theta}{K}\Big[\frac{m[2r^2(a^2-r^2)-(a^2-3r^2)\rho^2]}{\Omega\rho^4}+\frac{\Delta'\mathcal X}{2\Omega^3}\Big],\\
F_{\theta\varphi}={}&\frac{B\sin\theta\cos\theta}{K\Omega}\Big[\frac{2mr(r^4-a^4)}{\rho^4}+\frac{\Delta\,\mathcal X}{\Omega^2}\Big].\label{eq:Fthp}
\end{align}
All components are regular on the axes and at the horizons.

For $B=0$, $b=K_a=K=I=P=\Omega=1$ and Eq.~\eqref{eq:metric} with $\beta=1$ is the Kerr metric. In this case $(\Omega-1)/(\Omega B)=O(B)$, so $\bm A\to0$. For $a=0$ the solution is static and purely magnetic ($A_t=0$). For $m=0$ the metric is conformally flat, with constant invariants $F^2=2B^2K_a$ and $F\star F=0$. A conformally flat non-null electrovacuum is locally the BR universe \cite{Podolsky2025,Ovcharenko2026genuine}.

To first order in $B$ (with $\beta=1$) we have $\Omega=1+\frac12B^2(\Delta\sin^2\theta-a^2)+O(B^4)$, and therefore
\begin{align}
A_t&=-aB\Big(1-\frac{mr(1+\cos^2\theta)}{\rho^2}\Big),\nonumber\\
A_\varphi&=B\Big[\frac{a^2}{2}+\frac{\Delta\sin^2\theta}{2}-\frac{mr(a^2-r^2)\sin^2\theta}{\rho^2}\Big].\label{eq:weak}
\end{align}
Wald's potential on Kerr is $\bm A_{\rm W}=\frac B2(g_{\mu\varphi}+2ag_{\mu t})\dd x^\mu$ \cite{Wald1974}. Its time component equals $A_t$ above. For the azimuthal component,
\begin{align}
A_\varphi-A^{\rm W}_\varphi-\frac{Ba^2}{2}&=\frac{B\sin^2\theta}{2\rho^2}(r^2+a^2)(\Delta-r^2-a^2+2mr)\nonumber\\
&=0,
\end{align}
where $\Delta$ is the Kerr function. Hence $\bm A=\bm A_{\rm W}+\frac12Ba^2\dd\varphi+O(B^2)$, in agreement with Ref.~\cite{Ovcharenko2026genuine}.

\section{Horizons and extremality}\label{sec:horizon}
\begin{figure*}[t]
\centering\includegraphics[width=0.82\textwidth]{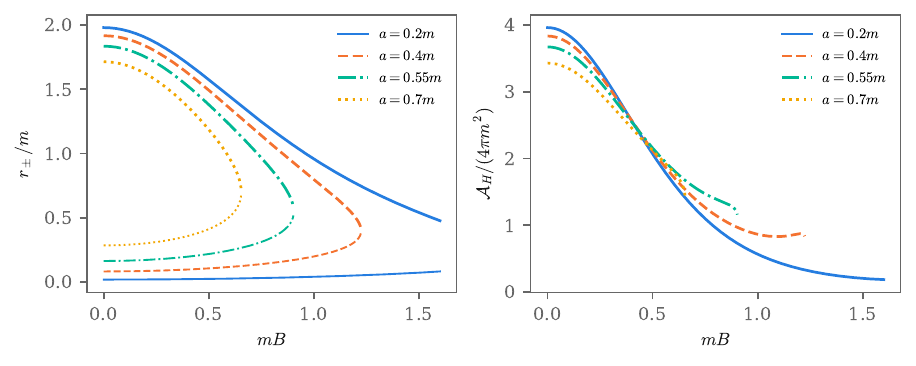}
\caption{Horizon radii versus $mB$ for several $a/m$ (left panel, upper branch $r_+$, lower branch $r_-$). The branches merge at the extremal field. The right panel shows the horizon area $\mathcal A_H=4\pi(r_+^2+a^2)/(KK_a)$.}
\label{fig:horizons}
\end{figure*}

\begin{figure}[t]
\centering\includegraphics[width=\columnwidth]{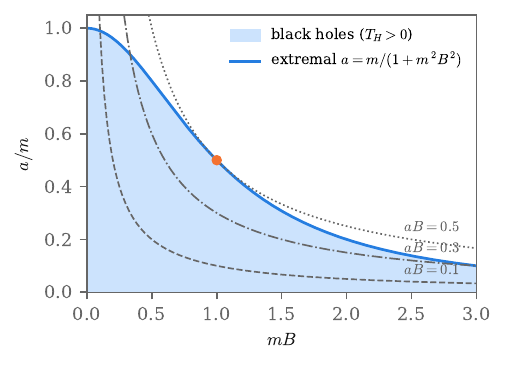}
\caption{Parameter space $(mB,a/m)$. The shaded region contains non-extremal black holes and the solid curve is the extremal curve \eqref{eq:extremal}. Thin lines show constant $aB$, and the line $aB=\frac12$ touches the extremal curve at $mB=1$.}
\label{fig:domain}
\end{figure}

Horizons are the zeros of $g^{rr}=\Omega^2Q/\rho^2$. Since $\Omega^2>0$ and $I>0$, they are the roots of $\Delta$,
\begin{equation}
r_\pm=\frac{m\pm\sqrt{m^2-a^2b^4}}{b^2},\qquad r_+r_-=a^2 ,\label{eq:horizons}
\end{equation}
so that $b^2(r_+^2+a^2)=2mr_+$ on the outer horizon.
Black holes require $a/m\le1/(1+m^2B^2)$ \cite{Ovcharenko2026genuine}, which also implies $K_a>0$. The horizon relation gives
\begin{equation}
\Delta'(r_+)=\frac{b^2(r_+^2-a^2)}{r_+}.\label{eq:Dprime}
\end{equation}
At fixed $(m,a)$, $r_+$ decreases and $r_-=a^2/r_+$ increases with $B$ until the two merge (Fig.~\ref{fig:horizons}). The double root $\Delta(r_e)=\Delta'(r_e)=0$ gives $r_e=m/b^2$ and $m^2=a^2b^4$, so that
\begin{equation}
a_e=\frac{m}{1+m^2B^2},\qquad r_e=a,\qquad K_a=b^{-2},\quad K=P=1 .\label{eq:extremal}
\end{equation}
Since $\Delta''(r_e)=2b^2>0$, the root is double, and $\Delta=b^2(r-a)^2$ exactly. Along the extremal curve $aB=mB/(1+m^2B^2)\le\frac12$. Conversely, at fixed $(a,B)$, Eq.~\eqref{eq:extremal} is the quadratic $aB^2m^2-m+a=0$, with roots
\begin{equation}
m_\mp=\frac{1\mp\sqrt{1-4a^2B^2}}{2aB^2},\label{eq:branches}
\end{equation}
which are real only for $aB\le\frac12$. The branch $m_-=a+a^3B^2+\dots$ connects to extremal Kerr, while $m_+\simeq1/(aB^2)$ has no Kerr limit. The branches merge at $aB=\frac12$, $mB=1$ (Fig.~\ref{fig:domain}). For the original solution, by contrast, the extremality condition is $M^2I_2=a^2I_1^2$, and extremal holes exist for all $|aB|<1$ \cite[Eq.~(2.10)]{Siahaan2026meissner}.

\begin{figure*}[t]
\centering\includegraphics[width=0.92\textwidth]{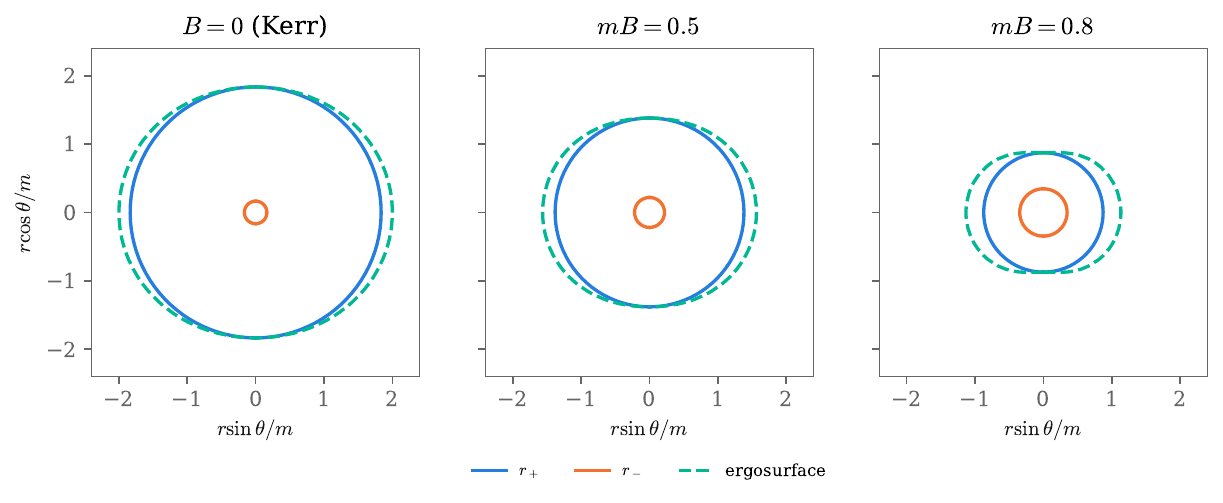}
\caption{Meridional sections of Kerr--BR$_0$ black holes with $a=0.55\,m$, showing the outer horizon $r_+$, the inner horizon $r_-$ and the ergosurface $Q=Pa^2\sin^2\theta$, for $B=0$, $mB=0.5$ and $mB=0.8$ (the extremal value is $mB\simeq0.905$). The outer horizon shrinks and the inner horizon grows with $B$.}
\label{fig:meridional}
\end{figure*}

The Killing vector $\partial_t$ becomes null where $g_{tt}=0$, i.e.\ on the ergosurface
\begin{equation}
Q=P\,a^2\sin^2\theta ,
\end{equation}
which touches the horizon on the axis and lies outside it elsewhere (Fig.~\ref{fig:meridional}). As $B$ grows at fixed $(m,a)$, the outer horizon and the ergosurface move inward together, and the inner horizon moves outward. Near a degenerate horizon $\sqrt{g_{rr}}=\rho/(\Omega\sqrt Q)\simeq b\rho_e/(r-a)$, with $\rho_e^2=a^2(1+\cos^2\theta)$. The proper distance to the horizon therefore diverges logarithmically, as for extremal Kerr. For a near-extremal hole it behaves as $b\rho_e\ln[1/(r_+-r_-)]$.

\section{Thermodynamic quantities}\label{sec:thermo}
The results of this section are those of Ref.~\cite{Kubiznak2026}. We rederive them because they enter the flux identities below.

\begin{figure}[t]
\centering\includegraphics[width=\columnwidth]{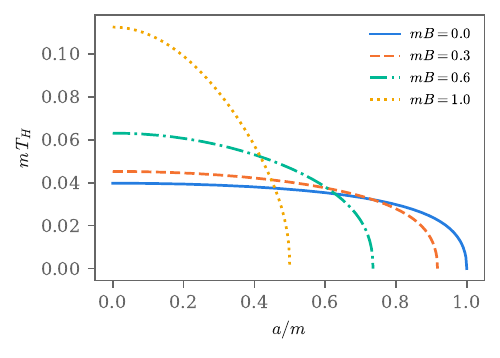}
\caption{Hawking temperature \eqref{eq:T} ($\beta=b$) versus $a/m$. Each curve ends at $a_e=m/(1+m^2B^2)$, where $T_H=0$.}
\label{fig:temp}
\end{figure}

On $\Delta=0$ the $Q$-term of Eq.~\eqref{eq:metric} drops out, so $g_{t\varphi}$ and $g_{\varphi\varphi}$ have a common factor $P\sin^2\theta/(\Omega^2\rho^2)$. Hence
\begin{equation}
\Omega_H=-\frac{g_{t\varphi}}{g_{\varphi\varphi}}\Big|_{r_+}=\frac{K\,a}{\beta(r_+^2+a^2)},
\end{equation}
which is independent of $\theta$, as required for a Killing horizon of $\chi=\partial_t+\Omega_H\partial_\varphi$. The surface gravity is unchanged by the conformal factor, which is regular and nonzero on the horizon ($\Omega^2|_{r_+}=K_a$). In the coordinates $t/\beta$ and $\varphi/K$ the bracket of Eq.~\eqref{eq:metric} has Carter form with $\Delta\to Q$. Therefore $\kappa=Q'(r_+)/[2\beta(r_+^2+a^2)]$ with $Q'(r_+)=K_a\Delta'(r_+)$, and Eq.~\eqref{eq:Dprime} gives
\begin{equation}
T_H=\frac{K(r_+^2-a^2)}{4\pi\beta r_+(r_+^2+a^2)} .\label{eq:T}
\end{equation}
$T_H$ vanishes exactly at extremality (Fig.~\ref{fig:temp}). On the horizon the induced metric has $\sqrt{\det h}=(r_+^2+a^2)\sin\theta/(KK_a)$, because $P$ and $\rho_+^2$ cancel. Hence
\begin{equation}
\mathcal A_H=\frac{4\pi(r_+^2+a^2)}{KK_a},\qquad S=\frac{\mathcal A_H}{4}=\frac{\pi b^2(r_+^2+a^2)}{K^2}.\label{eq:S}
\end{equation}

The Komar integral of $\eta=\partial_\varphi$ depends on the sphere, because the field carries angular momentum. Adding the electromagnetic term gives an $r$-independent charge
\begin{align}
J={}&-\frac{1}{8\pi}\oint\sqrt{-g}\,\nabla^r\eta^t\,\dd\theta\dd\varphi\nonumber\\
&+\frac1{4\pi}\oint A_\varphi\sqrt{-g}F^{tr}\dd\theta\dd\varphi=\frac{ma}{K^2}.\label{eq:J}
\end{align}
Under $A_\varphi\to A_\varphi+c$ the electromagnetic term changes by $c\,q_e$. Since $q_e=0$ for Kerr--BR$_0$, $J$ is gauge invariant. In the original, charged, solution this term would be gauge dependent.

The bare Komar mass grows with $r$, so it does not define the mass. With $\beta=b$ and $M=m/(Kb)$, the Christodoulou--Ruffini relation $M^2=S/4\pi+\pi J^2/S$ holds \cite{Kubiznak2026}. Consequently
\begin{equation}
\dd M=T_H\dd S+\Omega_H\dd J,\qquad M=2(T_HS+\Omega_HJ),
\end{equation}
and the first law holds for independent variations of $m$, $a$ and $B$. No $\Psi_B\dd B$ term is needed. The reason is that the state is fixed by $(S,J)$ alone, and $B$ enters only through the map $(m,a,B)\mapsto(S,J)$. In the rescaled variables
\begin{equation}
\begin{gathered}
m=KbM,\qquad a=\tfrac{K}{b}\tilde a,\qquad r_+=\tfrac{K}{b}\tilde r_+,\\
\tilde B=\sqrt K\beta B=b^2\sqrt{K_a}\,B,
\end{gathered}\label{eq:rescaled}
\end{equation}
all of $T_H,S,\Omega_H,J$ take their Kerr form in $(M,\tilde a)$. At extremality $M=ab$, $J=M^2$, $S=2\pi M^2$ and $\Omega_H=1/(2M)$.

\section{Exact horizon fluxes}\label{sec:flux}
The magnetic flux through the cap $0\le\theta'\le\theta$ of the horizon is
\begin{equation}
\Phi(\theta)=\int\bm F=2\pi\big[A_\varphi(r_+,\theta)-A_\varphi(r_+,0)\big],
\end{equation}
which is invariant under gauge transformations that are regular on the horizon. On $\Delta=0$, Eq.~\eqref{eq:functions} gives $\Omega^2=K_a$ for all $\theta$. Only the last term of $\mathcal N_2$ then depends on $\theta$, and it vanishes on the axis. Therefore
\begin{equation}
\boxed{\Phi(\theta)=\frac{2\pi Bm\,r_+(r_+^2-a^2)}{K\sqrt{K_a}}\,\frac{\sin^2\theta}{r_+^2+a^2\cos^2\theta}.}\label{eq:flux}
\end{equation}
The total flux $\Phi(\pi)$ vanishes ($q_m=0$), but the hemisphere flux
\begin{equation}
\Phi_N=\Phi(\tfrac\pi2)=\frac{2\pi Bm(r_+^2-a^2)}{K\sqrt{K_a}\,r_+}
\end{equation}
does not. Flux enters through one hemisphere and leaves through the other. For $B\to0$, $\Phi_N\to2\pi Bm(r_+^2-a^2)/r_+=\pi B(r_+^4-a^4)/r_+^2$, which is the Wald--Kerr value \cite{Wald1974,BicakJanis1985}. At $a=0$ this is $\pi Br_+^2$.

\begin{figure}[t]
\centering\includegraphics[width=\columnwidth]{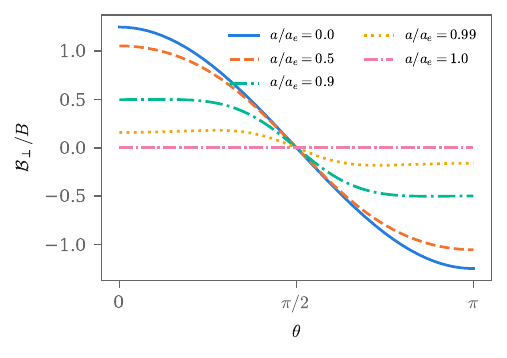}
\caption{Normal magnetic field \eqref{eq:Bperp} on the horizon versus $\theta$ for $mB=0.5$. It vanishes identically at extremality.}
\label{fig:bperp}
\end{figure}

Using $\partial_\theta(\sin^2\theta/\rho^2)=2\sin\theta\cos\theta(r^2+a^2)/\rho^4$, and dividing by $\sqrt{\det h}$, the normal field per unit proper area is
\begin{equation}
\mathcal B_\perp=\frac{F_{\theta\varphi}}{\sqrt{\det h}}\Big|_{r_+}=\frac{2Bm\sqrt{K_a}\,r_+(r_+^2-a^2)\cos\theta}{(r_+^2+a^2\cos^2\theta)^2}.\label{eq:Bperp}
\end{equation}
It is odd about the equator and decreases uniformly to zero as $a\to a_e$ (Fig.~\ref{fig:bperp}).

\begin{figure}[t]
\centering\includegraphics[width=\columnwidth]{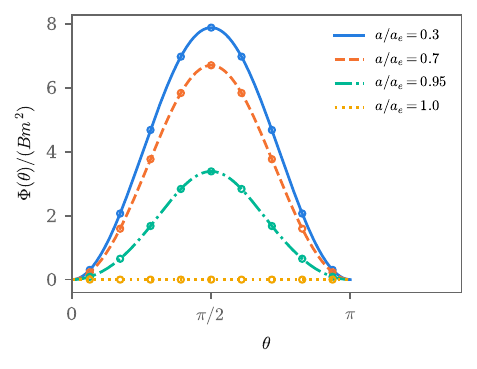}
\caption{Cap flux \eqref{eq:flux} for $mB=0.5$ (lines). The circles show the Wald flux \eqref{eq:waldmap} on Kerr$(M,\tilde a)$ with field $\tilde B$. The extremal profile vanishes identically.}
\label{fig:profiles}
\end{figure}

The flux can be expressed through the temperature. Eliminating $r_+^2-a^2$ between $\Phi_N$ and Eq.~\eqref{eq:T} (with $\beta=b$), and using Eq.~\eqref{eq:S}, $M=m/(Kb)$ and $KB/\sqrt{K_a}=\tilde B$, gives
\begin{equation}
\Phi_N=8\pi\,\tilde B\,M\,T_H\,S,\qquad \Phi(\theta)=\Phi_N\frac{r_+^2\sin^2\theta}{r_+^2+a^2\cos^2\theta}.\label{eq:fluxT}
\end{equation}
Inserting Eq.~\eqref{eq:rescaled} into Eq.~\eqref{eq:flux}, the factors of $K$ and $b$ cancel and
\begin{equation}
\Phi(\theta)=2\pi\tilde BM\tilde r_+(\tilde r_+^2-\tilde a^2)\frac{\sin^2\theta}{\tilde r_+^2+\tilde a^2\cos^2\theta}.\label{eq:waldmap}
\end{equation}
This is exactly the cap flux of Wald's field $\tilde B$ on a Kerr black hole of mass $M$ and rotation $\tilde a=J/M$, since on that horizon $A^{\rm W}_\varphi=\tilde BM\tilde r_+(\tilde r_+^2-\tilde a^2)\sin^2\theta/\tilde\rho_+^2$. The exact, non-linear horizon flux therefore equals the linear test-field flux on the Kerr hole with the same $(M,J)$ (Fig.~\ref{fig:profiles}). The non-extremal horizon geometry itself differs from Kerr ($P\ne1$), so the correspondence is a property of the flux, not of the metric.

Consider next the electric flux. Maxwell's equations are conformally invariant, so $\sqrt{-g}F^{tr}$ can be computed from the bracket $\hat g=\Omega^2g$ of Eq.~\eqref{eq:metric}. For $\hat g$, $\sqrt{-\hat g}=\rho^2\sin\theta/(\beta K)$ and $\hat g^{rr}=Q/\rho^2$. At the horizon, $Q\hat g^{tt}\to-\beta^2(r_+^2+a^2)^2/\rho^2$ and $Q\hat g^{t\varphi}\to-\beta Ka(r_+^2+a^2)/\rho^2$. Hence
\begin{equation}
\sqrt{-g}F^{tr}\big|_{r_+}=\frac{\beta(r_+^2+a^2)^2\sin\theta}{K\rho_+^2}\,\partial_r(A_t+\Omega_HA_\varphi).
\end{equation}
Write $A_t+\Omega_HA_\varphi=(aB/\beta)G$, with $\mathcal R=r_+^2+a^2$ and
\begin{equation}
G=\frac{U}{\Omega}+\frac{1-\Omega^{-1}}{B^2\mathcal R},\qquad U=\frac{\mathcal N_2}{\mathcal R}-\mathcal N_1 .
\end{equation}
Using $\mathcal R-a^2=r_+^2$ and $2m-b^2r_+=b^2a^2/r_+$, one finds $U|_{r_+}=b^2a^2/\mathcal R$. Thus $G$ is constant on the horizon, which is therefore an equipotential of $\chi^\mu A_\mu$. Differentiating, and using Eqs.~\eqref{eq:dOm}, \eqref{eq:Dprime} and $1-B^2b^2a^2=K_a$,
\begin{equation}
\partial_rG\big|_{r_+}=\frac{m(r_+^2-a^2)}{\mathcal R\sqrt{K_a}}\Big[\frac{\sin^2\theta}{\mathcal R}-\frac{2\cos^2\theta}{\rho_+^2}\Big].\label{eq:dG}
\end{equation}
The resulting density is $\propto\partial_\theta[-\cos\theta\sin^2\theta/\rho_+^2]$, so the electric flux $\Psi(\theta)=\frac1{4\pi}\int\star\bm F$ through the cap is
\begin{align}
\Psi(\theta)&=-\frac{aBm(r_+^2-a^2)\cos\theta\sin^2\theta}{2K\sqrt{K_a}(r_+^2+a^2\cos^2\theta)}\nonumber\\
&=-\frac{a\cos\theta}{4\pi r_+}\Phi(\theta).\label{eq:Psi}
\end{align}
Each hemisphere is electrically neutral, with the induced charge separated in latitude. Like $\Phi$, $\Psi$ is proportional to $T_H$. Since $a/r_+=\tilde a/\tilde r_+$, $\Psi$ also coincides with its Wald--Kerr value.

\begin{figure}[t]
\centering\includegraphics[width=\columnwidth]{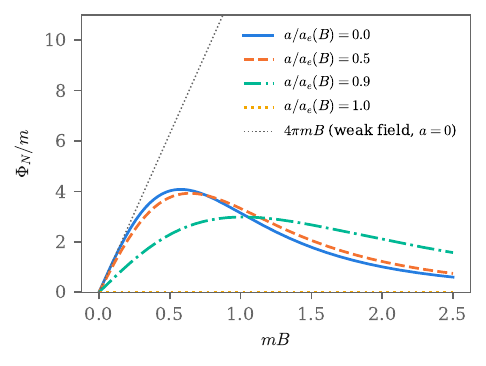}
\caption{Hemisphere flux $\Phi_N$ versus $mB$ at fixed $a/a_e(B)$. It is non-monotonic because $r_+$ shrinks as $B$ grows, and it vanishes on the extremal curve.}
\label{fig:flux}
\end{figure}

\section{Near-horizon geometry}\label{sec:nh}
For $m=ab^2$, Eq.~\eqref{eq:extremal} gives $\Delta=b^2(r-a)^2$, $I=b^{-2}+B^2b^2(r-a)^2$, $\Omega^2=b^{-2}+O((r-a)^2)$ and $\Omega_H=1/(2a\beta)$. We introduce
\begin{equation}
t=\frac{2a\beta}{\epsilon}\tau,\qquad r=a(1+\epsilon\lambda),\qquad \varphi=\psi+\frac{\tau}{\epsilon} .
\end{equation}
Then $Q=a^2\epsilon^2\lambda^2[1+O(\epsilon^2)]$ and $\rho^2\to a^2(1+\cos^2\theta)$, while the two one-forms of Eq.~\eqref{eq:metric} become
\begin{align}
\frac{\dd t}{\beta}-a\sin^2\theta\,\dd\varphi&=\frac a\epsilon(1+\cos^2\theta)\dd\tau-a\sin^2\theta\,\dd\psi,\nonumber\\
\frac{a\,\dd t}{\beta}-(r^2+a^2)\dd\varphi&=-2a^2(\dd\psi+\lambda\dd\tau)+O(\epsilon).
\end{align}
The four terms of the bracket tend to
\begin{align*}
&-a^2(1+\cos^2\theta)\lambda^2\dd\tau^2,\qquad a^2(1+\cos^2\theta)\frac{\dd\lambda^2}{\lambda^2},\\
&a^2(1+\cos^2\theta)\dd\theta^2,\qquad \frac{4a^2\sin^2\theta}{1+\cos^2\theta}(\dd\psi+\lambda\dd\tau)^2 .
\end{align*}
Multiplying by $\Omega^{-2}\to b^2$, the limit $\epsilon\to0$ gives
\begin{align}
\dd s^2={}&2M^2\Gamma(\theta)\Big[-\lambda^2\dd\tau^2+\frac{\dd\lambda^2}{\lambda^2}+\dd\theta^2+\Lambda^2(\dd\psi+\lambda\dd\tau)^2\Big],\nonumber\\
&\Gamma=\tfrac12(1+\cos^2\theta),\quad \Lambda=\frac{2\sin\theta}{1+\cos^2\theta},\quad M=ab .\label{eq:NHEK}
\end{align}

\begin{proposition}\label{prop:nhek}
The near-horizon limit of every extremal Kerr--BR$_0$ black hole is the NHEK geometry \cite{Bardeen1999} with mass $M=ab=m/b$. This equals the thermodynamic mass at extremality. The isometry group is $SL(2,\mathbb R)\times U(1)$, and the twist is $k=1$ for every $B$.
\end{proposition}

The field $B$ enters only through the overall scale $M=ab$. As $B\to0$, $M\to m$ and the NHEK limit of extremal Kerr is recovered. The horizon cross-section $2M^2\Gamma(\dd\theta^2+\Lambda^2\dd\psi^2)$ is the extremal Kerr horizon. The proper radial distance diverges logarithmically, since $\sqrt{g_{rr}}\simeq b\rho_e/(r-a)$ near $r_e$.

Consider now the Maxwell field. In the new coordinates $A_\tau=(2a\beta/\epsilon)(A_t+\Omega_HA_\varphi)$ and $A_\psi=A_\varphi$. At $r=a$, $\rho^2=a^2(1+\cos^2\theta)$ and $m=ab^2$. These give $\mathcal N_1=0$, so $A_t=0$, while $A_\varphi=\mathcal C_0$ is constant by Eq.~\eqref{eq:flux}. Eq.~\eqref{eq:dG} with $r_+=a$ gives $\partial_rG|_{r_e}=0$ for all $\theta$, and hence $\partial_\theta\partial_rG|_{r_e}=0$. Therefore
\begin{equation}
A_\tau=\frac{\mathcal C_0}{\epsilon}+O(\epsilon),\qquad A_\psi=\mathcal C_0+O(\epsilon).
\end{equation}
The constant part $\mathcal C_0(\dd\psi+\dd\tau/\epsilon)=\mathcal C_0\dd\varphi$ is pure gauge, so every component of $F$ in the near-horizon frame is $O(\epsilon)$ and
\begin{equation}
F^{\rm NH}_{\mu\nu}=0 .
\end{equation}
This is consistent with Proposition~\ref{prop:nhek}. NHEK is Ricci flat, so $T^{\rm NH}_{\mu\nu}=0$, and for a Maxwell field this forces $F=0$, since the energy density in an orthonormal frame is $(\mathbf E^2+\mathbf B^2)/8\pi$. Scalar invariants at $r=a(1+\epsilon\lambda)$ equal those of the scaled solution. Hence, on the extremal horizon, $F_{\mu\nu}F^{\mu\nu}=F_{\mu\nu}{\star F}^{\mu\nu}=0$, and the Kretschmann scalar takes its extremal-Kerr value with mass $M=ab$.

\section{The Meissner effect}\label{sec:meissner}
The proof of Ref.~\cite{Siahaan2026meissner} for the original solution uses $\Omega_x|_{r_e}=0$ and $\Omega_r|_{r_e}=B^2a$ [Eqs.~(3.1), (3.3) there], with $x=\cos\theta$. For Kerr--BR$_0$, Eq.~\eqref{eq:dOm} gives instead
\begin{align}
\partial_\theta\Omega\big|_{r_+}&=0\quad\text{(every horizon)},\label{eq:id1}\\
\partial_r\Omega\big|_{r_+}&=\frac{B^2b^2(r_+^2-a^2)\sin^2\theta}{2\sqrt{K_a}\,r_+}\xrightarrow{\;r_+=a\;}0 .\label{eq:id2}
\end{align}
The double-root conditions suffice, and the second identity is stronger than its counterpart. In the original solution the non-zero value $B^2a$ feeds a $\theta$-dependent term into $A_\varphi|_{r_e}$, which cancels only as $I_2=1-a^2B^2\to0$. In the genuine solution the only $\theta$-dependence of $A_\varphi|_{r_+}$ is the factor $(r_+^2-a^2)$ in Eq.~\eqref{eq:flux}.

\begin{proposition}[Meissner effect]\label{prop:meissner}
Let $mB\ne0$ and $a\le m/(1+m^2B^2)$. (a) The fluxes \eqref{eq:flux} and \eqref{eq:Psi} through every horizon cap are proportional to $T_H$. (b) They vanish identically if and only if the hole is extremal, $a=m/(1+m^2B^2)$. (c) At extremality the near-horizon Maxwell field and the invariants $F^2$ and $F\star F$ on the horizon vanish. (d) This holds for every admissible $B$, and the twist is $k=1$, so expulsion is not associated with a static near-horizon limit.
\end{proposition}
\begin{proof}
(a) is Eqs.~\eqref{eq:fluxT} and \eqref{eq:Psi}. For (b), the prefactors are non-zero, so $\Phi\equiv0$ iff $r_+^2=a^2$, which is $T_H=0$ and, by Eq.~\eqref{eq:horizons}, $m=ab^2$. (c) is Sec.~\ref{sec:nh}. (d) follows from Eq.~\eqref{eq:extremal}, which admits an extremal hole for every $B$, and from Proposition~\ref{prop:nhek}.
\end{proof}
Near extremality $\Phi_N\simeq16\pi^2\tilde BM^3T_H$, so expulsion is approached linearly in the temperature.

Five notions should be distinguished, namely (1) extremality, $T_H=0$, (2) zero total magnetic charge, $\Phi(\pi)=0$, (3) the local horizon field $\mathcal B_\perp$, (4) the hemisphere flux $\Phi_N$, and (5) complete expulsion, $F^{\rm NH}=0$.
For Kerr--BR$_0$, notions (1), (3), (4) and (5) are equivalent. Notion (2) holds for every Kerr--BR$_0$ hole, extremal or not.

\begin{figure}[t]
\centering\includegraphics[width=\columnwidth]{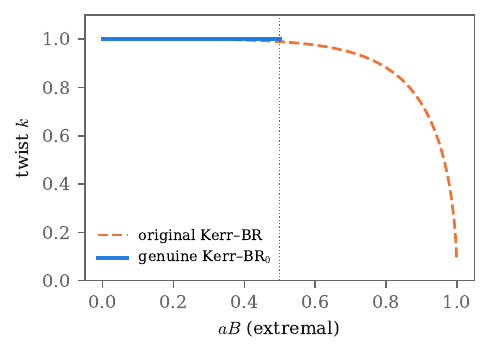}
\caption{Near-horizon twist of extremal configurations. The dashed curve is the original Kerr--BR solution, $k=2\sqrt{I_2}/(1+I_2)$ \cite{Siahaan2026meissner}, and the solid line is Kerr--BR$_0$ with $k\equiv1$ on its whole range $0\le aB\le\frac12$. The dotted line marks the Kerr--BR$_0$ bound $aB=\frac12$.}
\label{fig:twist}
\end{figure}

The original Kerr--BR hole carries a charge \cite{Ovcharenko2026genuine}. Its extremal near-horizon limit is a warped geometry with twist $k=2\sqrt{I_2}/(1+I_2)$ and gauge field $\mathcal Z(\dd\varphi+ky\dd\tau)$ \cite[Eqs.~(2.14)--(2.15)]{Siahaan2026meissner}. The field strength $\mathcal Zk\,\dd y\wedge\dd\tau$ of this gauge field is non-zero. Its flux vanishes only as $aB\to1^-$ \cite[Eq.~(3.8)]{Siahaan2026meissner}, which is allowed for charged holes \cite{Gurlebeck2018}. The genuine hole has the near-horizon data of uncharged extremal Kerr, with $k=1$ and no field, and it cannot reach $aB\to1$ at all (Fig.~\ref{fig:twist}, Table~\ref{tab:compare}).

\begin{table*}[t]
\centering\small
\caption{Extremal near-horizon (NH) data and horizon flux.}\label{tab:compare}
\begin{tabular}{@{}lll@{}}
\toprule
Solution & NH geometry & Flux at extremality\\
\midrule
Kerr + Wald field & NHEK, $k=1$ & $0$ \cite{King1975,BicakJanis1985}\\
Kerr--Newman & KN NH, $k<1$, $F\ne0$ & own-charge flux remains \cite{Gurlebeck2018}\\
Kerr--Melvin & effective KN angle & expelled \cite{BicakHejda2015}\\
original Kerr--BR & warped, $k=2\sqrt{I_2}/(1+I_2)$, $F\ne0$ & $O(\sqrt{I_2})$, $\to0$ as $aB\to1^-$ \cite{Siahaan2026meissner}\\
Kerr--BR$_0$ & NHEK, $M=ab$, $k=1$, $F=0$ & $0$ for all $B$, $\Phi_N\propto T_H$\\
\bottomrule
\end{tabular}
\end{table*}

\section{Discussion}\label{sec:disc}
The rotation $F\to F\cos\alpha+\star F\sin\alpha$ leaves the metric unchanged and maps the solution to one in an electric or dyonic BR field. Under it, $(\Phi,4\pi\Psi)$ rotate into each other. Both are proportional to $T_H$ and $F^{\rm NH}=0$, so Proposition~\ref{prop:meissner} holds in every duality frame. $\Phi$ and $\Psi$ are integrals of $\bm F$ and $\star\bm F$ and are therefore gauge invariant. The potential is not, since $A_\varphi|_{\rm axis}\ne0$ in Eq.~\eqref{eq:potential}, and only differences of $A_\varphi$ enter.

The same rescaling that makes $(T_H,S,\Omega_H,J,M)$ Kerr-like \cite{Kubiznak2026} also maps the horizon fluxes onto Wald's, with the effective field $\tilde B=\sqrt K\beta B$.

The Blandford--Znajek power scales as $\Omega_H^2\Phi^2$ \cite{Blandford1977}. In the vacuum field of Kerr--BR$_0$, Eq.~\eqref{eq:fluxT} gives $\Omega_H^2\Phi_N^2\propto\Omega_H^2T_H^2$, which vanishes at extremality. In a conducting magnetosphere, however, currents largely suppress the expulsion \cite{Komissarov2007}. These vacuum results therefore do not by themselves imply jet quenching.

\section{Conclusions}\label{sec:conc}
We have obtained the horizon electromagnetic field of the genuine Kerr--BR black hole exactly in $B$. The cap fluxes \eqref{eq:flux} and \eqref{eq:Psi} are proportional to $T_H$, through $\Phi_N=8\pi\tilde BMT_HS$. They are equal to the Wald fluxes on the Kerr hole with the same mass and angular momentum. The extremal throat is exactly NHEK with $M=ab$ and carries no Maxwell field. The BR field is therefore fully expelled from the extremal horizon for every admissible $B$, consistent with the general theorem for uncharged horizons \cite{Gurlebeck2017}. This contrasts with the original Kerr--BR solution, where expulsion requires $aB\to1^-$. The difference is due to its charge, not to a static limit. Extremal genuine holes exist only for $aB\le\frac12$. Natural next steps are the Kerr/CFT analysis of the genuine solution, which by Proposition~\ref{prop:nhek} reduces to that of extremal Kerr with $M=ab$, and the extension of the flux identity to the charged KN--BR family.

\section*{CRediT authorship contribution statement}
\textbf{Abeer M. Albalahi:} Conceptualization, Validation, Formal analysis, Writing -- review \& editing.
\textbf{M. Rizwan:} Conceptualization, Methodology, Software, Investigation, Visualization, Writing -- original draft.
\textbf{Amjad E. Hamza:} Validation, Investigation, Writing -- review \& editing.
\textbf{Z. Yousaf:} Supervision, Methodology, Validation, Writing -- review \& editing.
\textbf{Akbar Ali:} Validation, Resources, Writing -- review \& editing.

\section*{Declaration of competing interest}
The authors declare that they have no known competing financial interests or personal relationships that could have appeared to influence the work reported in this paper.

\section*{Data availability}
No data were generated or analysed in this study.

\section*{Acknowledgements}
This research did not receive any specific grant from funding agencies in the public, commercial, or not-for-profit sectors.

\bibliographystyle{elsarticle-num}
\bibliography{references}
\end{document}